# Unraveling Microscopic Roles of Fe and Ni in High-$T_C$ Layered Ferromagnet $(Fe_{1-x}Ni_x)_5GeTe_2$

Rabindra Basnet,[1] Junwei Tong,[2] Xiangcheng Liu,[2] Gicela Saucedo Salas,[3] Shrinkhala Sharma[1], Abhisekh Bajgain,[1] Nicholas P. Butch,[3,4] Xiaoqin Li[2], and Ramesh C. Budhani[1,3*]

*[1]Department of Physics, Morgan State University, Baltimore, MD, 21251, USA*
*[2]Department of Physics, The University of Texas at Austin, Austin, Texas 78712, USA*
*[3]Maryland Quantum Materials Center, Department of Physics, University of Maryland, College Park, Maryland 20742, USA*
*[4]NIST Center for Neutron Research, 100 Bureau Drive, Gaithersburg, MD 20899-6102, USA*

## Abstract

The van der Waals (vdW) magnets provide an exciting platform for fundamental studies of long-range spin ordering in restricted dimensions. However, their applicability to ambient-temperature spintronic devices requires materials with high ordering temperature ($T_C$). In this context, the discovery of $Fe_5GeTe_2$ and the increase in its $T_C$ upon substitution of Ni at Fe sites are remarkable developments. In as much as Fe and Ni possess similar atomic size and chemical characteristics, their roles in establishing the magnetic order of enhanced $T_C$ in $(Fe_{1-x}Ni_x)_5GeTe_2$ need to be investigated in detail. Here, we address this particular issue using dc magnetization, coupled with ferromagnetic resonance (FMR), Brillouin light scattering (BLS), specific heat, and electrical transport measurements on samples with $x$ in the range of 0 to 0.40. Substituting 40% of the Fe sites with Ni dramatically increases the $T_C$ by about ~50% from ≈ 316 K to ≈ 476 K, together with an enhancement of magnetic anisotropy. Beyond simple ionic substitution, FMR measurements indicate that Ni incorporation enhances the orbital contribution through modification of the local Fe electronic environment, leading to stronger magnetic anisotropy. Simultaneously, the hole carrier density decreases, but there is a rise in the density of states at the Fermi level, as revealed by Hall coefficient and specific heat measurements, respectively. In addition, the anomalous Hall response enhances despite a reduced net magnetic moment with increasing Ni content. Collectively, these results indicate that Ni substitution drives a reconstruction of the Fe/Ni-derived electronic states near the Fermi level, modifying Fe/Ni-Te hybridization and optimizing the balance between localized magnetic moments and itinerant spin-polarized states. This electronic-structure reconstruction, together with local Fe-site rearrangements, is likely responsible for the robust ferromagnetic order in Ni-substituted compositions. These findings elucidate the roles of Fe and Ni in vdW magnets and provide a pathway for stabilizing above-room-temperature ferromagnetism in 2D spintronic materials.

*ramesh.budhani@morgan.edu

# I. INTRODUCTION

The group III transition metals constitute a principal class of magnetic materials owing to their partially filled $3d$ orbitals [1]. Among them, iron, cobalt, and nickel have remained at the forefront, given their high Curie temperatures ($T_\mathrm{C}$), large saturation magnetization, and good electrical conductivity [2], which are far superior to those of rare-earth elemental magnets [3]. While the $3d$ ferromagnets and their alloys have been studied extensively over the past several decades, the search for new classes of $3d$ elements-based magnetic compounds of varying dimensionality and exotic functionality is an emergent topic of research [3,4]. Unlike the relatively uniform three-dimensional (3D) magnetic exchange primarily governed by itinerant $3d$ electronic states in Fe, Co, and Ni [5], their solid-state compounds exhibit more intricate lattice-dependent magnetic interactions and electronic structures shaped by site-specific environments. Further complexity arises in van der Waals (vdW) systems due to dimensionality effects. The resulting interplay between lattice, charge, spin, and orbital degrees of freedom gives rise to a wide spectrum of emergent behaviors in Fe, Co, and Ni-based vdW compounds, spanning from localized [6–10] to itinerant [11–16], antiferromagnetic (AFM) [6–12], and ferromagnetic (FM) [13–16] states to altermagnetism [17–19].

The diverse behavior of $3d$ vdW magnets calls for a microscopic understanding of element-specific contributions to the underlying magnetic and electronic properties. A prototypical vdW system to address this issue is the high-$T_\mathrm{C}$ itinerant ferromagnet $\mathrm{Fe}_N\mathrm{GeTe}_2$ (FGT; $N$ = 3, 4, and 5) [20–22], where controlled substitution of Ni is readily achieved [23–25], providing a well-defined tuning parameter to modulate the moment polarization and $3d$ electronic states at the Fermi level ($E_\mathrm{F}$) and thereby tailor the strength and nature of magnetic interactions. In FGT, the strongly correlated Fe $3d$ electrons give rise to itinerant-localized duality beyond the Stoner picture, where these states play a key role in stabilizing the high-$T_\mathrm{C}$ FM state [26–28]. Ni substitution alters the $3d$ electron count that modifies band filling and hybridization, consequently tuning the magnetic order. Interestingly, the pure Ni-based counterparts, $Ni_3GeTe_2$ [16] and $Ni_5GeTe_2$ [23], crystallized in an identical vdW structural framework exhibit a paramagnetic (PM) ground state, reflecting the fundamentally distinct functions of Fe and Ni atoms in this system.

Such a dramatic evolution from ferro- to paramagnetism, despite sharing a common atomic order and local bonding environment, has motivated composition-dependent studies of FGT [23–25]. These investigations reveal that partial Ni substitution in FGT affects the ordered state non-trivially [23–25]. For example, the FM order in $Fe_3GeTe_2$ is completely suppressed above 30% substitution of the Fe sites with Ni [25]. In contrast, replacing Ni up to ~40% in bulk [23,24] and thin film [29] $Fe_5GeTe_2$ strengthens FM interactions, while still higher concentrations attenuate them, ultimately driving the system to a PM ground state beyond ~86% [23,24]. The suppression of ferromagnetism upon Ni substitution is understandable given the PM nature of pure Ni compounds [16,23]. However, the stronger FM order in the compositions below 40% Ni-substituted $Fe_5GeTe_2$ remains counterintuitive. Furthermore, even light (~15%) Ni substitution in $Fe_5GeTe_2$ surprisingly quenches the low-temperature non-collinear spin order [24]. In addition to modifying the magnetic ground state, replacing Ni for Fe also significantly alters the electronic structure, including the density of states at the Fermi level [$D(\mathrm{E_F})$] and electronic correlation [30]. The complex response of $Fe_5GeTe_2$ to Ni substitution likely originates from its unusual rhombohedral structure (space group $R\bar{3}m$), comprising three inequivalent Fe sites (Fe1, Fe2, and Fe3) within each layer. The Fe1 atoms, in particular, possess two possible split-sites above or below the Ge plane [13,31], which promotes vacancies and stabilizes a $(\sqrt{3} \times \sqrt{3})R30°$ supercell structure. Such structural distortion breaks inversion symmetry and induces Dzyaloshinskii–Moriya interactions (DMI) [32], giving rise to an unusual low-temperature non-collinear spin order [24,32]. Ni substitution occurs preferentially at Fe1 sites in $Fe_5GeTe_2$ [23], modifying nearest-neighbor Fe-Fe interactions, local ordering, and site-dependent effective masses and electron correlations [30], which underscores the non-trivial contributions of Fe and Ni in $Fe_5GeTe_2$.

Despite the close chemical similarity and comparable atomic size of Fe and Ni, the microscopic role of Ni substitution in $Fe_5GeTe_2$ remains poorly understood. Here, we combine magnetization, ferromagnetic resonance (FMR), Brillouin light scattering (BLS), electrical transport, and thermodynamic measurements to investigate the evolution of the magnetic properties with Ni concentration in $(Fe_{1-x}Ni_x)_5GeTe_2$ ($0 \leq x \leq 0.40$). We observe a monotonic increase in $T_C$ and magnetic anisotropy with Ni substitution up to 40%. Remarkably, this enhances $T_C$ by nearly 50% while substantially suppressing the net magnetic moment, a behavior that cannot be readily explained within a conventional local-moment framework. The accompanying changes in carrier density, anomalous Hall response, density of states at the Fermi level, and orbital-to-spin moment ratio indicate that Ni substitution reconstructs the Fe/Ni-Te 3*d*-5*p* hybridized electronic states, thereby enhancing the localized character of the Fe/Ni 3*d* moments while simultaneously modifying the itinerant spin-polarized Te 5*p* ligand states that mediate FM exchange. These findings establish electronic-structure modification in addition to local Fe-site rearrangement as a key mechanism governing the evolution of magnetic order in $Fe_5GeTe_2$ and provide broader insight into the design and optimization of high-$T_C$ vdW magnets.

## II. EXPERIMENT

The single crystals of $(Fe_{1-x}Ni_x)_5GeTe_2$ ($x$ = 0, 0.15, 0.25, and 0.40) are synthesized using the isothermal chemical vapor transport (ICVT) method. This approach was employed to suppress impurity Fe-Te secondary phases typically formed in conventional CVT growth under temperature gradients [33]. The stoichiometric mixture of Fe (99.98%), Ni (99.996%), Ge (99.999%), and Te (99.99%), all purchased from Thermo Fisher Scientific, with iodine (~20 mg) as the transport agent was sealed in an evacuated (pressure ~$10^{-5}$ Torr) quartz ampoule using an oxygen-acetylene torch and heated in a horizontal two-zone furnace at 750 °C (both zones) for 10 days. The ICVT technique yielded ~10-16 $mm^2$ single crystals of pristine $Fe_5GeTe_2$ with flat and shiny surfaces, whereas Ni-substituted crystals were relatively small, typically ~2-4 $mm^2$. The elemental compositions of all samples were analyzed by energy-dispersive X-ray spectroscopy (EDX), and their crystallographic structure by X-ray diffraction (XRD). The magnetization and electrical transport measurements were performed in a physical property measurement system equipped with a 9-tesla superconducting magnet. For magnetization measurements above 400 K, a vibrating sample magnetometer made by Microsense was used. The ferromagnetic resonance (FMR) measurements were performed using a broadband grounded coplanar waveguide (GCPW)-based spectrometer over a frequency range of 3–12 GHz with an RF input power of −20 dBm [34]. The single crystals were placed on the signal line of the GCPW such that the mutually perpendicular static and RF magnetic fields ($H_{\mathrm{RF}}$) were along the sample plane (i.e., *ab*-plane) in these experiments. A ~100 μm thick mica sheet was inserted between the sample surface and signal line of the GCPW for electrical isolation. For field-modulated detection, a small-amplitude ac magnetic field generated by a pair of Helmholtz coils was superimposed on the dc magnetic field at a modulation frequency of 650 Hz. The resulting FMR response was detected using a lock-in amplifier. The specific heat capacity of the crystals was measured in a PPMS Dynacool system. Brillouin light scattering (BLS) spectra of magnons were acquired in a backscattering geometry under normal incidence at room temperature. A 10× objective was used to focus a 488 nm laser onto the sample and to collect the backscattered light. A relatively low laser power of 4.7 mW was used throughout the measurements to minimize laser-induced heating of the sample. The backscattered light was analyzed using a tandem Fabry–Pérot interferometer (TFP-1, JRS Scientific Instruments).

## III. RESULTS AND DISCUSSION

The structural unit cell in $Fe_5GeTe_2$ (Fig. 1a) consists of three identical atomic layers separated by vdW gaps, with Fe-Ge slabs sandwiched between Te layers in an ABC stacking sequence [31,35]. Due to split-site occupancy and possible vacancies, the outermost Fe atoms labeled as Fe1, are depicted as partially filled spheres to distinguish them from the fully occupied Fe2 and Fe3 sites. EDX analysis confirms the systematic incorporation of Ni into the $Fe_5GeTe_2$ lattice, with measured compositions consistent with the nominal values within experimental uncertainty. The EDX spectra display clear Fe, Ge, and Te signatures for the pristine sample, whereas the relative Ni peak intensity progressively grows across the series with increasing $x$ (Fig. 1b). The $(Fe_{1-x}Ni_x)_5GeTe_2$ samples with compositions $x$ = 0, 0.15, 0.25, and 0.40 retain the same crystal structure, as evidenced by the identical high-intensity (00*L*) XRD peaks seen in Fig. 1(c) (left panel). However, the Bragg peaks systematically shift to lower angles with increasing Ni content $x$ (right panel; Fig. 1c), corresponding to an expansion of interplanar spacing ($d$), as quantified in Fig. 1(d). Since the Ni substitution is mostly non-random and preferentially occurs at disordered Fe1 sites [23], the enhancement of $d$ can be attributed to the reduced layer corrugation, allowing adjacent layers to relax farther apart.

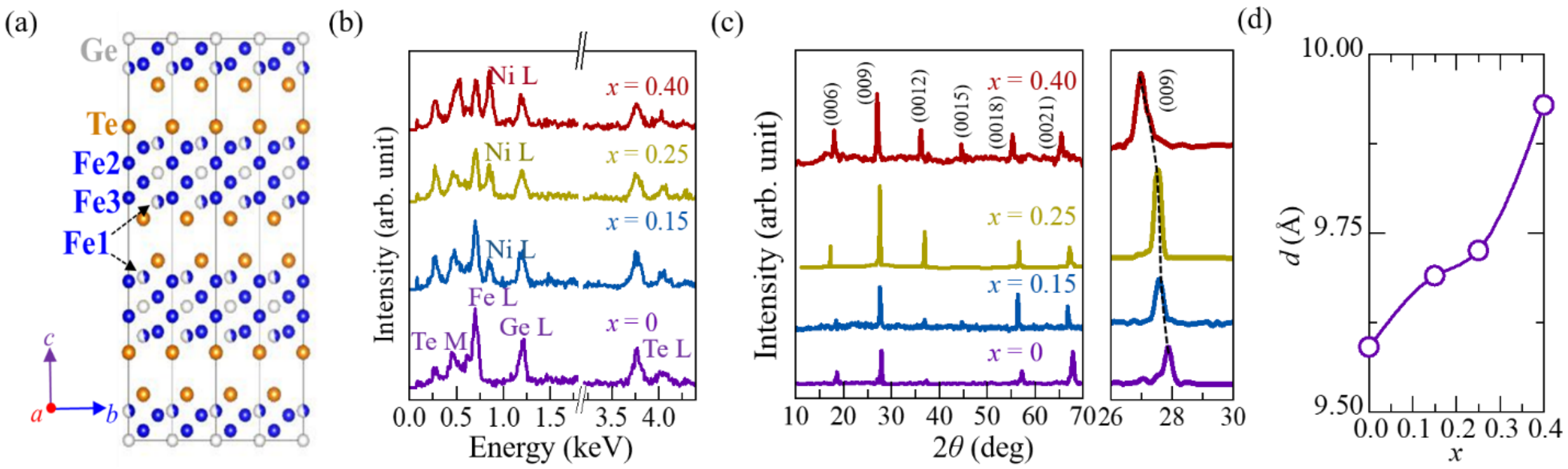

***FIG. 1.*** *(a) The crystal structure of $Fe_5GeTe_2$ showing a, b, and c axes. Here, $Fe_5GeTe_2$ crystallizes in a rhombohedral structure (space group $R\bar{3}m$). The non-equivalent Fe sites are labeled as Fe1, Fe2, and Fe3. The partially filled blue spheres denote the Fe1 atoms, whereas solid blue spheres represent Fe2 and Fe3 atoms. (b) EDX spectra of $(Fe_{1-x}Ni_x)_5GeTe_2$ ($0 \leq x \leq 0.40$) single crystals. The characteristic Fe, Ge, and Te peaks are observed for all compositions, while the Ni-related peaks emerge in substituted samples. (c) X-ray diffraction results of the same single crystals used for XRD measurements showing (00L) reflection. The right panel shows the (009) diffraction peak. (d) Variation of effective layer spacing (d) with increasing Ni content x.*

Such substitution-driven lattice modification is expected to influence magnetic properties. To investigate this, the temperature dependence of susceptibility ($\chi$) has been measured under in-plane ($H//ab$; $\chi_{ab}$) and out-of-plane ($H//c$; $\chi_c$) magnetic fields of $\mu_0H = 0.1$ T in a zero-field-cooling (ZFC) protocol (Fig. 2a). Remarkably, the $T_C$ (marked by black arrows) increases from $\approx 316$ K at $x = 0$ to $\approx 476$ K at $x = 0.40$, as summarized in Fig. 2(b). Additionally, below $T_C$, $Fe_5GeTe_2$ features a broad hump near $T^* \approx 160$ K in $\chi_{ab}$ but absent in $\chi_c$ (Fig. 2a). This low-temperature anomaly is stabilized only under low magnetic fields (<0.5 T) [24] and has been attributed to a noncollinear spin state primarily confined to the *ab*-plane with a slight canting of up to ~30° towards the out-of-plane direction [24], which may originates from the competition between FM exchange, magnetocrystalline anisotropy, and DMI [24,32]. Earlier studies have reported a DMI energy ranging from $(0.4 \text{ to } 12.0) \times 10^{-4}$ $J/m^2$ in this compound [32,36,37], equivalent to ~10% of exchange interactions, and plays a primary role in inducing non-collinear spin texture at low temperatures [32]. The field-dependent magnetization [$M(H)$] measured from $T = 400$ to 10 K under $H//ab$ (upper panels) and $H//c$ (lower panels) configurations (Fig. 3a) reveals a small magnetic anisotropy. For $x = 0$, the saturation field ($H_S$) for in-plane magnetization is comparable to that of out-of-plane magnetization at $T = 10$ K (Fig. 3e), indicating a nearly isotropic magnetic order. Thus, the presence of non-negligible DMI, combined with relatively weaker magnetic anisotropy, accounts for the noncollinear spin order in $Fe_5GeTe_2$.

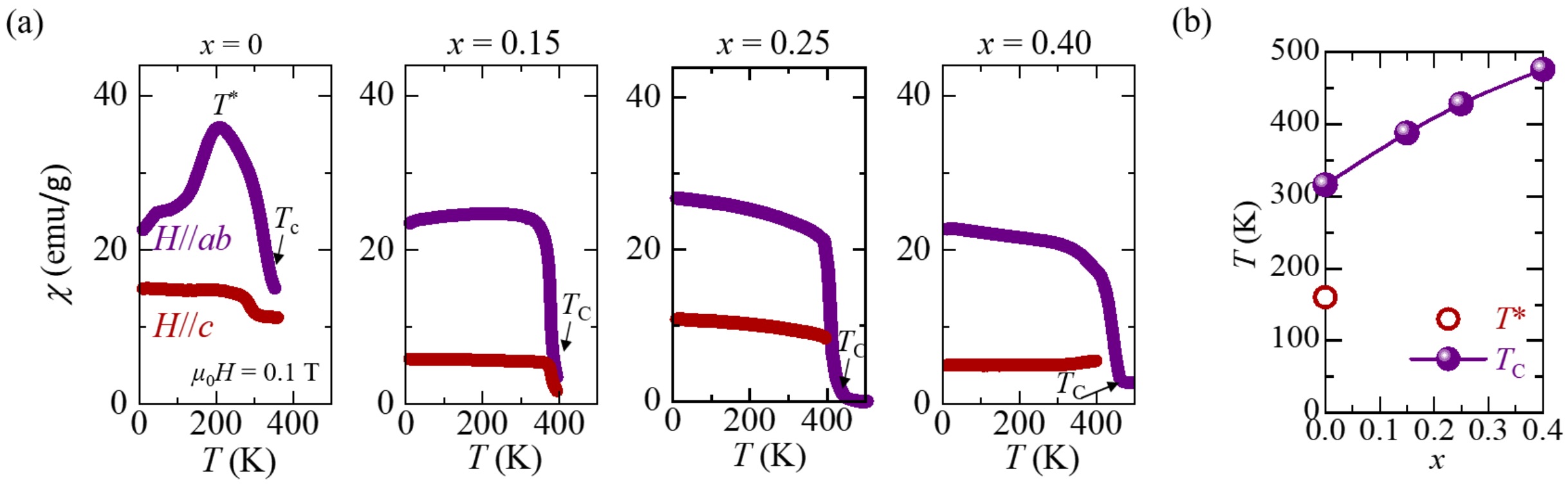

***FIG. 2.*** *(a) Temperature dependence of susceptibility ($\chi$) for $x = 0$, 0.15, 0.25, and 0.40 samples with $H//ab$ and $H//c$ magnetic fields of 0.1 T under a ZFC protocol. The black arrow denotes the PM to FM transition temperature $T_C$. The characteristic temperature $T^* \approx 160$ K for $x = 0$ depicts the low-temperature magnetic anomaly. (b) Evolution of $T^*$ and $T_C$ with increasing Ni content $x$.*

Interestingly, unlike $Fe_5GeTe_2$, no low-temperature anomaly is observed in either $\chi_{ab}$ or $\chi_c$ measurements at 0.1 T for Ni-substituted samples (Fig. 2a). Even in the sample with the lowest Ni concentration, $x = 0.15$, there is no signature representing $T^*$ in the $\chi(\mathrm{T})$ data down to 10 K. This behavior suggests that Fe moments stabilize a canted or noncollinear spin textures, whereas Ni atoms promote a more collinear moment configuration, indicating a strong sensitivity of the noncollinear spin state to Ni substitution in this compound. The Ni substitution also promotes magnetic anisotropy, as seen in the behavior of $H_s$, which drops systematically with increasing $x$ for in-plane magnetization but rises for $M(\mathrm{H})$ along the *c*-axis (Fig. 3e), leading to a greater anisotropy between the two orientations. This increase in anisotropy presumably prevents spin canting away from the easy axis, thereby favoring a robust collinear moment alignment towards the *ab*-plane. Thus, the simultaneous strengthening of exchange interactions and anisotropy may progressively counteract the dominant influence of the DMI energy in FGT. This seemingly destabilizes the canted spin texture and the low-temperature noncollinear magnetic state of FGT with Ni substitution.

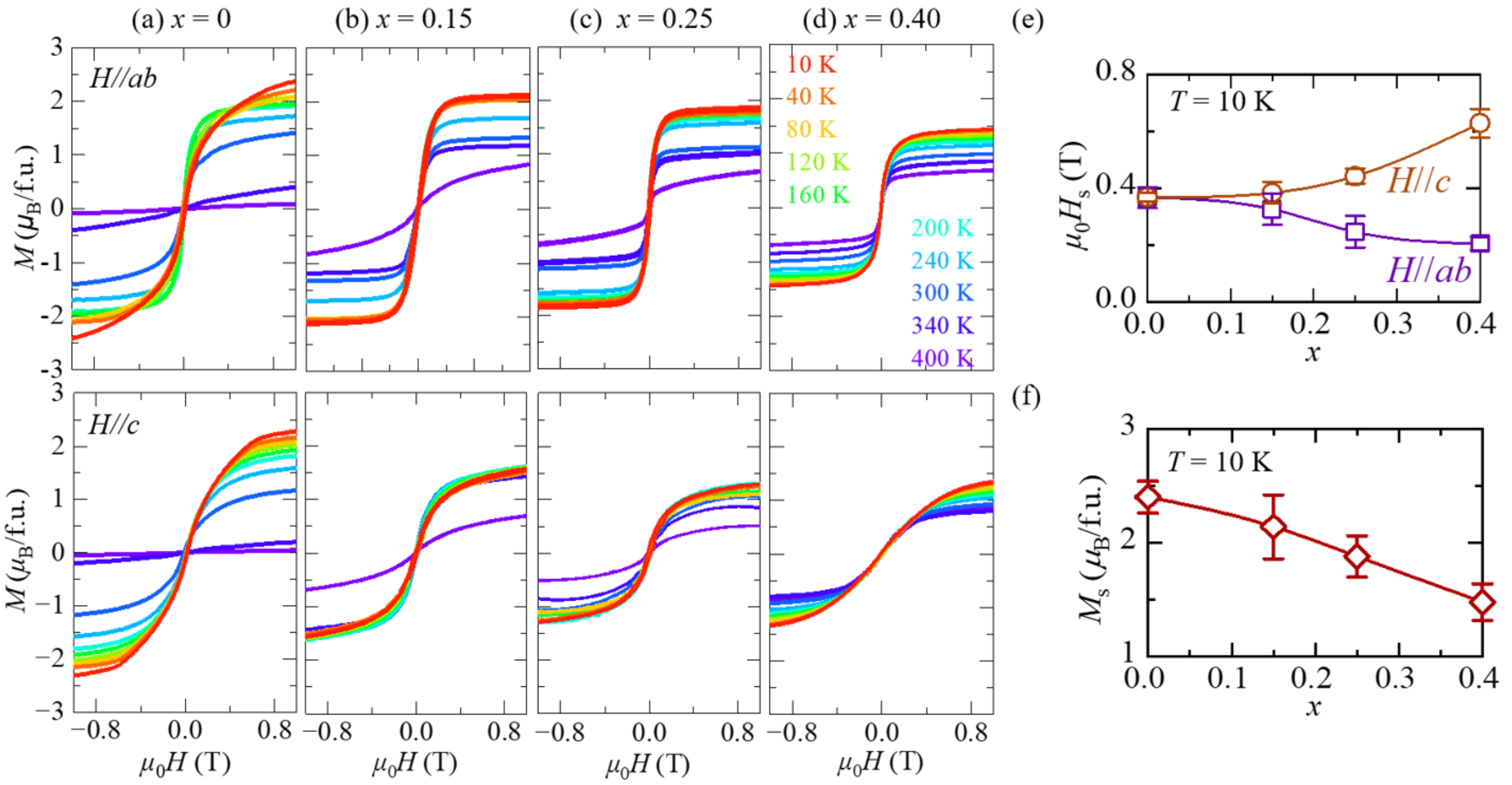

***FIG. 3.*** *The $M(H)$ measurements for (a) $x = 0$, (b) 0.15, (c) 0.25, and (d) 0.40 samples for $H//ab$ (upper panels) and $H//c$ (lower panels) from $T = 400$ K to 10 K. (e) Doping dependence of in-plane and out-of-plane critical fields ($H_S$) for magnetization saturation at $T = 10$ K. (f) Doping dependence of saturation magnetization ($M_S$) at $T = 10$ K. The $H_S$ and $M_S$ for each composition are extracted from the $M(H)$ plots presented in Fig. 3(a-d).*

To elucidate the microscopic mechanism underlying the remarkable sensitivity of the magnetic properties of FGT to Ni substitution, we carried out broadband FMR measurements on the $x = 0$ and 0.40 samples at room temperature (Fig. 4). As illustrated in Fig. 4(a), the static magnetic field $H$ and the microwave magnetic field $H_{RF}$ are applied in the *ab*-plane and are perpendicular to each other. The magnetization vector $M$ consequently precesses around the effective magnetic field at the Larmor frequency. Resonance occurs when this precession frequency matches the microwave excitation frequency ($f$), resulting in microwave absorption and a corresponding change in transmission. Field-swept FMR spectra were acquired by varying $H$ at fixed microwave frequencies, as shown in Figs. 4(b and c). The resonance field $H_r$ and linewidth $\Delta H$ were extracted by fitting each spectrum with the derivative of a two-component Lorentzian function containing symmetric and antisymmetric contributions [38],

$$\frac{\mathrm{d}P}{\mathrm{d}H} = \mathrm{K}_1 \frac{4\mathrm{d}H(H-H)}{[4(H-H_r)^2+(\mathrm{d}H)^2]^2} - \mathrm{K}_2 \frac{(\mathrm{d}H)^2-4(H-H_r)^2}{[4(H-H_r)^2+(\mathrm{d}H)^2]^2}, \quad (1)$$

where $\mathrm{K}_1$ and $\mathrm{K}_2$ are the symmetric and antisymmetric coefficients, and $H$ is the applied DC field. The $H_\mathrm{r}$ as a function of frequency is plotted in Fig. 4(d), which enables quantitative extraction of the effective magnetic parameters through the Kittel dispersion. The frequency dependence of the extracted $H_\mathrm{r}$ field values was fitted using the in-plane Kittel relation (Fig. 4d),

$$f = \gamma' \surd[(H_\mathrm{r} + 4\pi M_\mathrm{eff})H_\mathrm{r}], \quad (2)$$

where $\gamma'$ is the reduced gyromagnetic ratio and $M_\mathrm{eff}$ is the effective magnetization given by $4\pi M_\mathrm{eff} = 4\pi M_\mathrm{S} - 2K_\perp/M_\mathrm{S}$, where $K_\perp$ is the perpendicular uniaxial anisotropy energy density, with $K_\perp > 0$ representing an out-of-plane easy-axis contribution. The Kittel fits yield $\gamma'$ and $M_\mathrm{eff}$ for both samples. The magnitude of the gyromagnetic ratio, $|\gamma|$, was calculated from $\gamma'$ using $\gamma' = |\gamma|/2\pi$ and subsequently used to determine the Landé $g$-factor ($g$) via the relation $g = |\gamma|\hbar/\mu_\mathrm{B}$. The $g$-factor increases from $g = 2.09 \pm 0.03$ for $x = 0$ to $g = 2.48 \pm 0.16$ for $x = 0.40$. Concurrently, $M_\mathrm{eff}$ decreases from $0.078 \pm 0.008$ T to $0.062 \pm 0.004$ T. For $x = 0$, the $g$-factor lies close to the spin-only value $g_\mathrm{S} \approx 2$, which accounts for its relatively weak magnetic anisotropy, as discussed above. Further, the $g$-factor provides insight into the relative orbital and spin contributions through the approximate relation [39]: $\mu_\mathrm{L}/\mu_\mathrm{S} = (g - 2)/2$, where $\mu_\mathrm{L}$ is the orbital moment per spin, and $\mu_\mathrm{S}$ is the spin moment. Accordingly, the $\mu_\mathrm{L}/\mu_\mathrm{S}$ increases from $\approx 0.045$ for $x = 0$ to $\approx 0.24$ for $x = 0.40$, corresponding to about a fivefold enhancement of the orbital contribution relative to the spin moment. A greater $\mu_\mathrm{L}/\mu_\mathrm{S}$ value generally indicates an enhanced localized character of magnetic moments in the substituted samples [40]. A previous study revealed that the magnetic moments in $Fe_5GeTe_2$ originate from the interplay between relatively localized Fe $3d$-states and itinerant spin-polarized Te $5p$ ligand states arising from strong Fe $3d$-Te $5p$ hybridization near $E_\mathrm{F}$ [41]. As shown in Fig. 3(f), the saturation magnetization ($M_\mathrm{s}$) reduces systematically on replacing Ni for Fe. Thus, the increase in $\mu_\mathrm{L}/\mu_\mathrm{S}$ ratio, together with the reduced $M_\mathrm{s}$, suggests a Ni-induced modification of the hybridized Fe/Ni-Te electronic states.

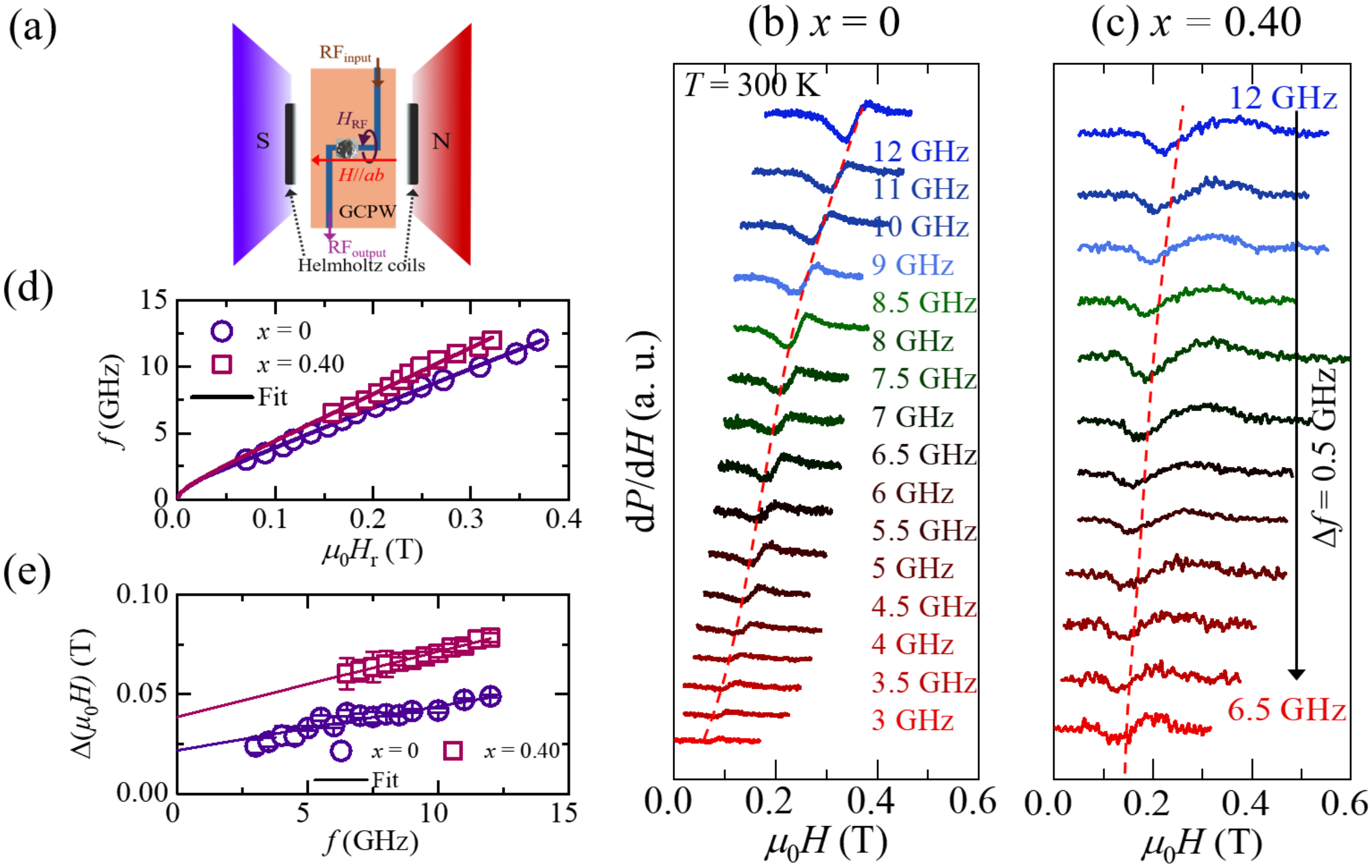

***FIG. 4.*** *Ferromagnetic Resonance spectra at room temperature. (a) Schematic illustration of the grounded co-planar waveguide on which the crystal is glued with Apizone-N grease such that the ab-plane of the crystal is on the waveguide, and both H and $H_{RF}$ fields lie within the ab-plane of the crystal. The microwave absorption spectra recorded at different frequencies for (b) $x = 0$ and (c) $x = 0.40$ compositions. (d) Input frequency ($f$) as a function of resonance field $H_r$. The solid lines indicate fitting of $f$ vs $H_r$ to a function presented in equation 2 (main text). (e) Linewidth ($dH$) as a function of $f$. The solid lines indicate fitting of $dH$ vs $f$ to a function presented in equation 3 (main text).*

The frequency dependence of $\Delta H$ for the $x = 0$ and 0.40 samples is shown in Fig. 4(e). For both compositions, $\Delta H$ increases approximately linearly with frequency and was fitted using,

$$\Delta H = (4\pi\alpha/\gamma) f + \Delta H_0, \quad (3)$$

where $\alpha$ is the Gilbert damping parameter, and $\Delta H_0$ represents the frequency-independent inhomogeneous broadening. The extracted $\alpha$ increases substantially from $(0.032 \pm 0.003)$ for $x = 0$ to $(0.056 \pm 0.002)$ for $x = 0.40$. This increment in damping reflects stronger dissipation of the magnetization dynamics in the Ni-substituted sample, potentially associated with enhanced spin-orbit-mediated relaxation. Combined with the increased *g*-factor and orbital-to-spin moment ratio, the enhanced damping further points to Ni-driven changes in the Fe/Ni-Te hybridized states.

Such modulation is expected to influence not only the local orbital and spin moments but also the propagation of collective spin excitations through the exchange network. We therefore investigated the evolution of magnon dynamics using BLS spectroscopy. Figure 5 presents the BLS spectra measured under different magnetic fields along the *ab*-plane at room temperature. While no discernible magnon signal was detected in a pristine compound (Fig. 5a), the Ni-doped samples exhibit well-defined, field-dependent magnon peaks (Figs. 5b and d). The peak frequencies systematically increase with increasing magnetic field, confirming their magnetic origin and showing good agreement with the FMR measurements. The absence of a detectable magnon signal in pristine $Fe_5GeTe_2$ under identical measurements may arise from its proximity to $T_C$ (Fig. 2b), which could weaken its magnetic response near room temperature. In contrast, the pronounced BLS signals observed in the Ni-doped samples demonstrate the feasibility of probing their collective spin excitations and establish the foundation for future investigations of magnon dispersion, propagation, and transport using spatially resolved micro-BLS and wavevector-resolved (*k*-resolved) BLS techniques.

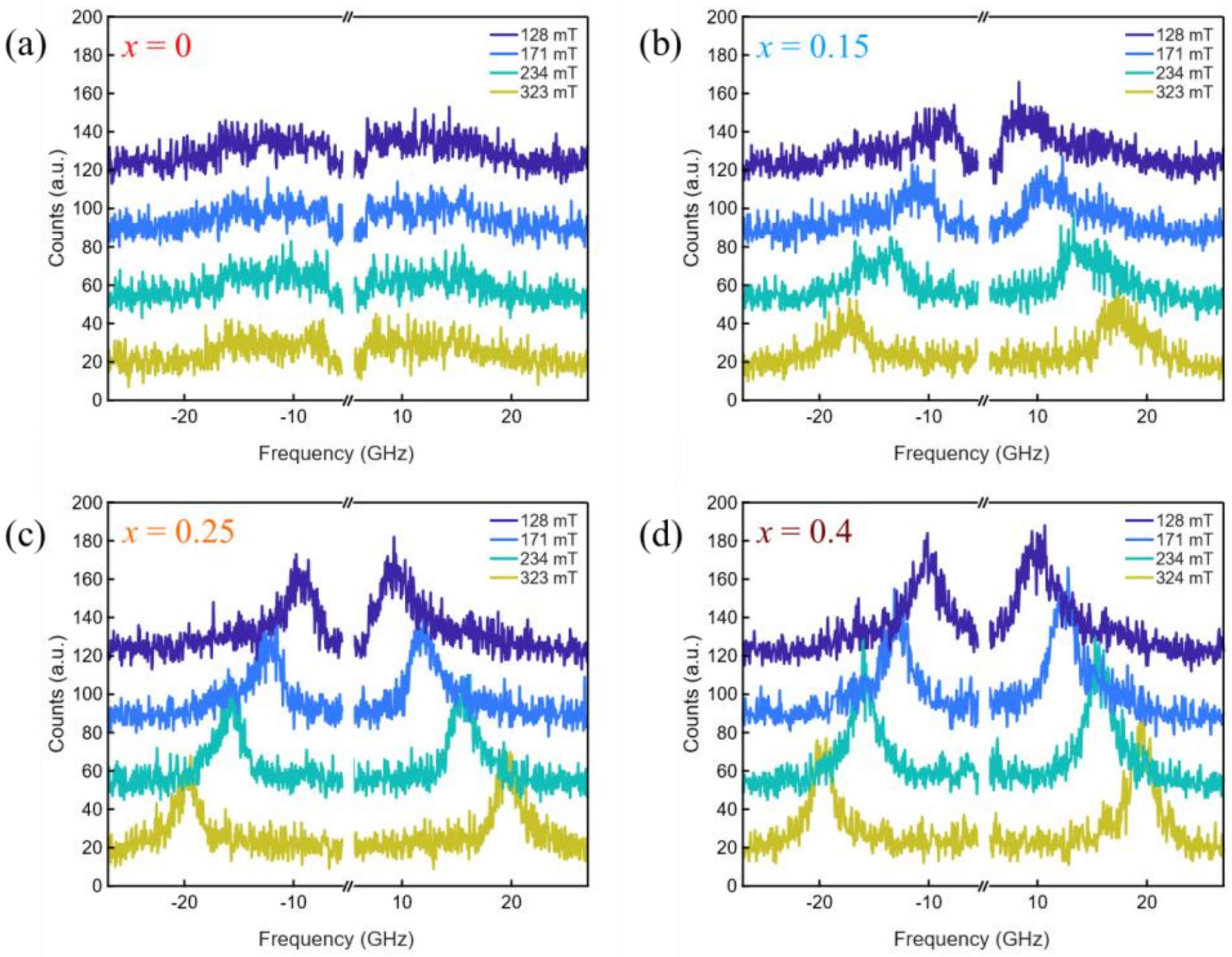

***FIG. 5.*** *BLS spectra at room temperature. The spectra are taken at several in-plane magnetic fields labeled in the figure legends. Panels (a)-(d) correspond to* $x = 0, 0.15, 0.25$*, and* $0.40$*, respectively.*

The enhancement of magnetic anisotropy with Ni substitution can be understood from the increased orbital moment through stronger spin-orbit coupling (SOC). However, the pronounced rise in $T_C$ at 40% Ni concentration is surprising. An earlier work proposed that the $T_C$ in $Fe_5GeTe_2$ is primarily governed by isotropic Fe-Fe exchange interactions [30]. Ni substitution optimizes the nearest-neighbor Fe-Fe distances and effective coordination numbers [30], thereby strengthening FM interactions and enhancing $T_C$. Nevertheless, such structural and atomic rearrangements alone may not fully account for the huge ~50% increment in $T_C$ due to 40% Ni substitution. This is because the $T_C$ enhancement is accompanied by a decrease in the saturation moment from ~2.40 $\mu_B$/f.u. for $x = 0$ to ~1.48 $\mu_B$/f.u. for $x = 0.40$ (Fig. 3f), corresponding to a change of approximately ~38%, which exceeds the theoretical reduction of nearly ~20-24% expected from a simple Fe and Ni ionic replacement [42]. Notably, this behavior is in stark contrast to Ni-substituted $Fe_3GeTe_2$ [43], where the reduction of the spin moment and the subsequent weakening of FM exchange interactions directly suppress $T_C$. Such distinct behavior highlights the complex evolution of magnetism with Ni substitution in $Fe_5GeTe_2$, where the dramatic enhancement of $T_C$ cannot be understood within a conventional local-moment exchange picture. Instead, Ni substitution not only reduces the average magnetic moment but may also modify the magnetic polarization of the remaining Fe moments through reconstruction of the Fe/Ni-Te 3*d*-5*p* hybridized electronic states near the Fermi level. Therefore, the large increase in $T_C$ on partial Ni substitution likely originates from the optimal modulation of orbital hybridization, bandwidth, and exchange interactions driven by an unconventional mechanism involving the interplay between localized moments and itinerant spin-polarized states.

Such substitution-driven tuning of electronic bands near the Fermi energy can be probed via electrical transport measurements. To elucidate this, we measured the temperature dependence of longitudinal resistivity [$\rho_{xx}$(T)]. As seen in Fig. 6(a), the $x = 0$ composition exhibits overall metallic $\rho_{xx}$(T), with a distinct slope change in the vicinity of $T_C$ and $T^*$ that are marked by the magenta and yellow triangles, respectively, corresponding to the two critical temperatures derived from the $\chi_{ab}$ data in Fig. 2(a). The Ni-substituted samples, $x = 0.15$, 0.25, and 0.40, also remain metallic over the temperature range $T$ = 10 to 400 K (Fig. 6a). For $x$ = 0.15, a subtle resistivity anomaly is resolved near $T_C$, but there is no signature of $T^*$, confirming the rapid quenching of the noncollinear spin state upon light (~15%) Ni substitution. In contrast, no discernible features appear in $\rho_{xx}$(T) for $x$ = 0.25 and 0.40 samples, indicating the absence of a magnetic anomaly within the measured temperature range and supporting the elevated $T_C$ exceeding 400 K in these compositions. These results demonstrate that resistivity measurements capture the signatures of magnetic phase transitions via spin-dependent scattering processes.

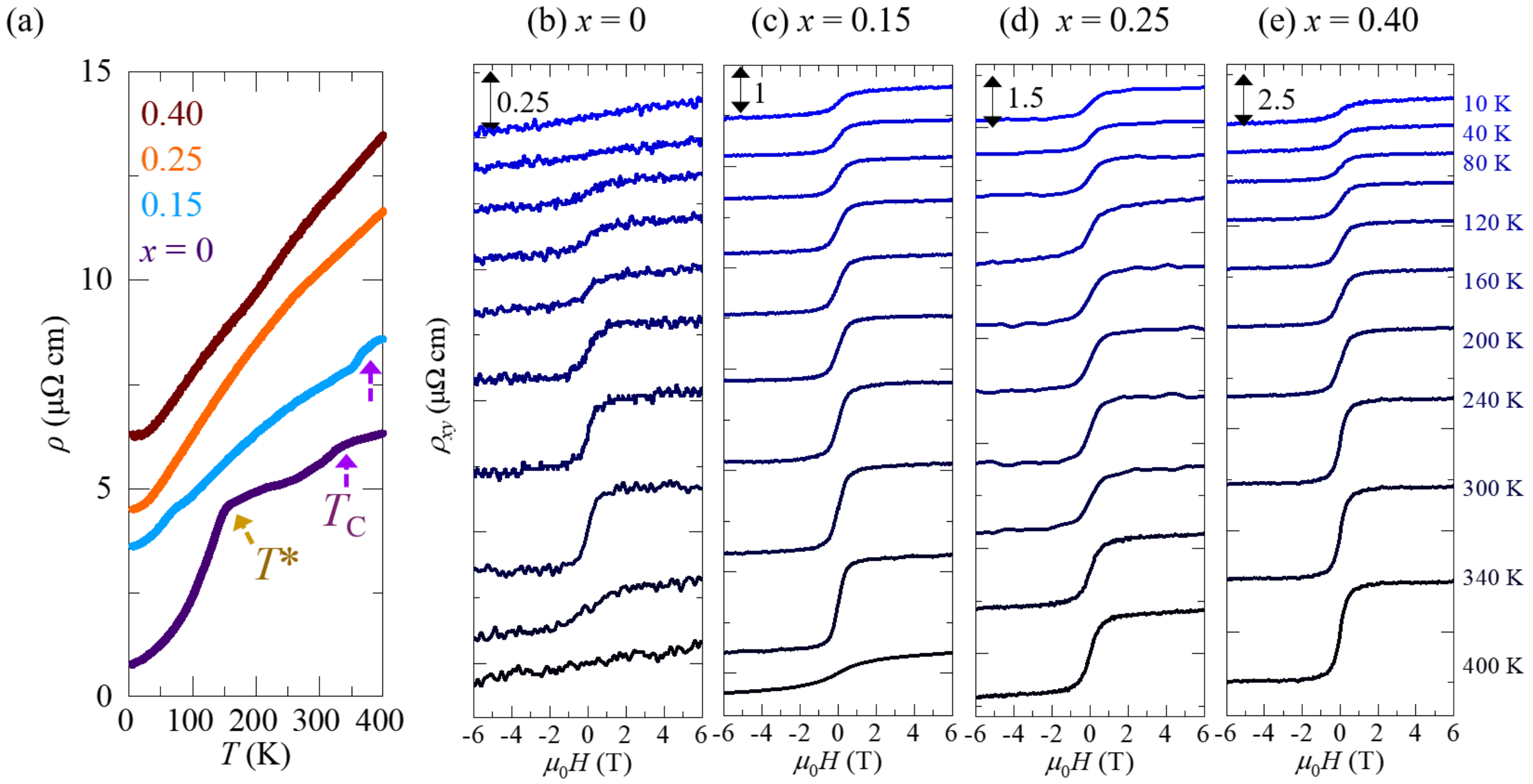

***FIG.6.*** *(a) Temperature dependence of longitudinal resistivity ($\rho$) for $x$ = 0, 0.15, 0.25, and 0.40 compositions of $(Fe_{1-x}Ni_x)_5GeTe_2$ crystals at zero magnetic field. The magenta and gold solid triangles represent $T_C$ and $T^*$, respectively. Field dependence of Hall resistivity ($\rho_{xy}$) from $T$ = 400 K to 10 K for (b) $x$ = 0, (c) 0.15, (d) 0.25, and (e) 0.40 compositions. The $\rho_{xy}(H)$ data in Figs. 4(b-e) are shifted for clarity.*

We performed the measurements of Hall resistivity ($\rho_{xy}$) at temperatures $T$ = 10-400 K for all the compositions to further establish the effect of magnetic ordering on electronic transport (Figs. 5b-e). The $\rho_{xy}$ of all samples, which has contributions from the anomalous Hall effect (AHE) below $T_C$, can be expressed as [44]:

$$\rho_{xy} = \rho^{H}{}_{xy} + \rho^{AH}{}_{xy} = R_{\mathrm{H}}H + \rho^{AH}{}_{xy}, \quad (4)$$

where $\rho^{H}{}_{xy}$ and $R_{\mathrm{H}}$ are the normal Hall resistivity and Hall coefficient, respectively, whereas $\rho^{AH}{}_{xy}$ is the AHE resistivity. We first discuss the nature of the ordinary Hall coefficient $R_{\mathrm{H}}$, which is extracted at each temperature from the linear slope of $\rho_{xy}$ vs $H$ in the high-field regime (>2 T). Using the magnitude and sign of $R_{\mathrm{H}}$, the carrier type and density ($n$) were determined as a function of temperature for all compositions (Fig. 7a). For $x = 0$, the electronic transport is dominated by hole-type carriers, with concentration $n$ varying from $\approx (3.8 \pm 0.3)$ to $(4.6 \pm 0.4) \times 10^{21}$ $cm^{-3}$ over the entire temperature range. Notably, the Hall resistivity remains nearly linear above ~2 T for all the compositions (Figs. 5b-e), indicating that multiband contributions are negligible, as they would typically produce nonlinear $\rho_{xy}(\mathrm{H})$. Therefore, the charge transport is governed by a single hole-type carrier in the measured field range. The Ni-substituted samples likewise exhibit hole-dominated transport with no discernible temperature dependence of $n$ (Fig. 7a), and the hole density decreases systematically by nearly an order of magnitude with increasing Ni content up to $x = 0.40$. The systematic decrease in hole density with increasing Ni content suggests that Ni substitution may progressively modify the electronic states near the Fermi level.

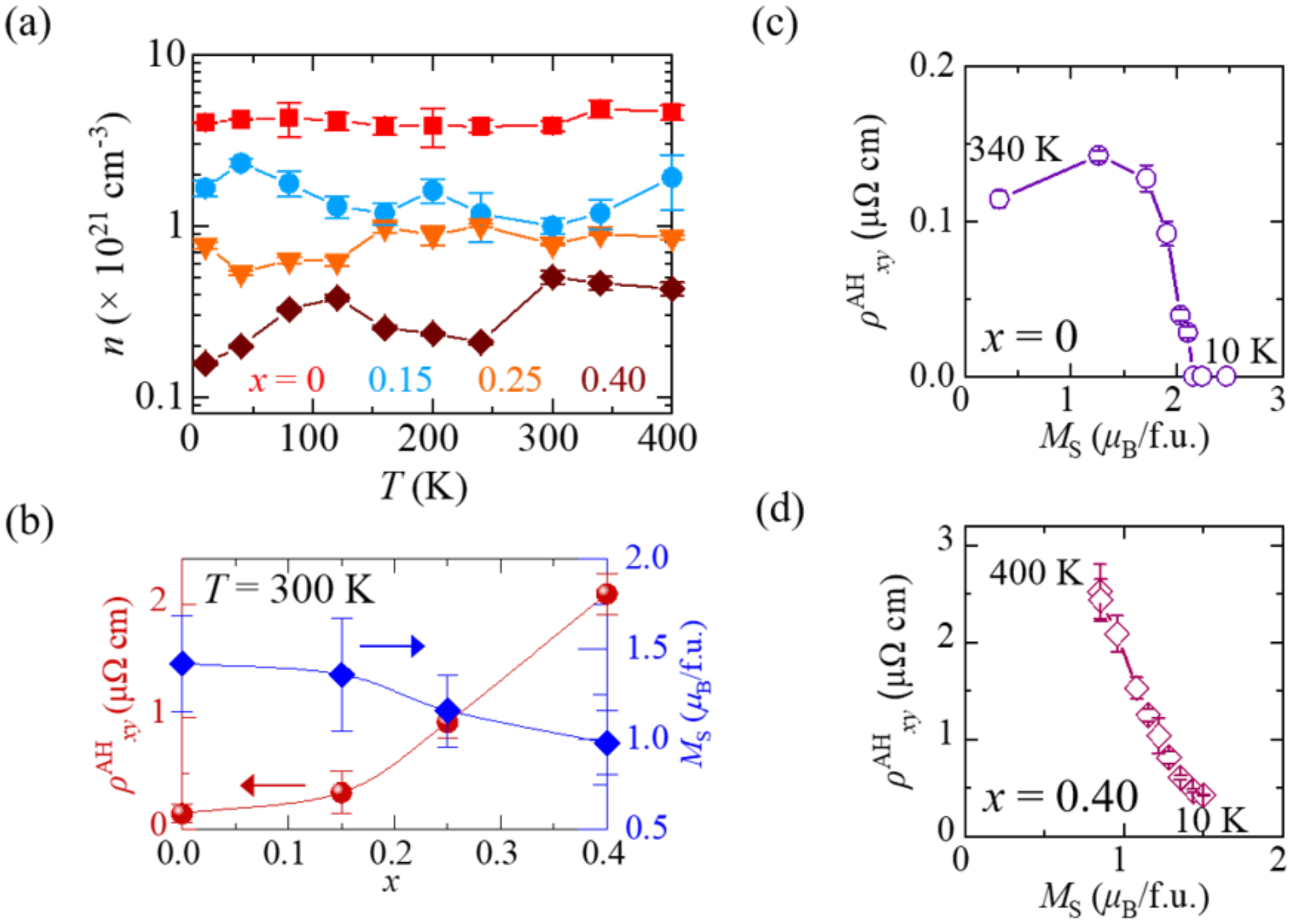

***FIG. 7.*** *(a) Temperature dependence of the carrier density (n) for all the measured compositions. (b) Doping dependence of anomalous Hall resistivity (*$\rho^{AH}{}_{xy}$*; left vertical axis) extracted by*

*subtracting the normal Hall component from the total Hall effect data and the $M_S$ (right vertical axis) deduced from the M(H) plot at T = 300 K. Scaling between $\rho^{AH}_{xy}$ and $M_S$ for (c) x = 0 and (d) x = 0.4 samples.*

The anomalous Hall effect provides direct insight into the evolving magnetic and electronic order, owing to its dependence on magnetization and Berry-curvature-driven band structure [44]. The $\rho^{AH}_{xy}$ is determined by subtracting the normal Hall component ($\rho^{H}_{xy} = R_{\mathrm{H}}H$) from the total Hall effect data. The AHE signal for $x = 0$ vanishes at low temperature (Fig. 6b), whereas it persists down to $T = 10$ K for $x = 0.15$, 0.25, and 0.40 (Figs. 6c-e), consistent with their distinct low-temperature magnetic behavior. At room temperature, the $\rho^{AH}_{xy}$ increases systematically with Ni substitution (Fig. 7b; left vertical axis), despite the concurrent reduction in the net moment (Fig. 7b; right vertical axis). This result indicates that the AHE is not governed solely by net magnetization, as seen in a clear breakdown of simple scaling between $\rho^{AH}_{xy}(\mathrm{H})$ and $\mathrm{M}(H)$ (Figs 6c and d). In $x = 0$, $\rho^{AH}_{xy}$ is strongly suppressed at low temperature despite the larger $M_{\mathrm{s}}$, consistent with disruption of the collinear ferromagnetic state by the low-temperature noncollinear spin texture. In contrast, the $x = 0.40$ sample exhibits an order of magnitude larger $\rho^{AH}_{xy}$ even with a reduced $M_{\mathrm{S}}$ compared to $x = 0$. Moreover, the $\rho^{AH}_{xy}$ for this sample increases as $M_{\mathrm{s}}$ decreases toward high temperature. This unusual trend implies that electronic-structure effects provide a sizable contribution to the AHE in Ni-substituted compositions. This inference is consistent with the FMR results and the systematic decrease in hole carrier density.

Electronic band reconstruction is also expected to influence the density of states at the Fermi level [$D(E_F)$]. To examine the evolution of $D(E_F)$ with Ni substitution, we measured the zero-field specific heat $C(\mathrm{T})$ of $x = 0$ and 0.40 crystals over the temperature *range* 5-20 K, as shown in the inset of Fig. 8. The $C(\mathrm{T})$ at low temperature follows the conventional form $C/T = \gamma + \beta T^2$, where $\gamma T$ and $\beta T^3$ are electronic and phonon specific-heat, respectively (Fig. 8). Here, $\gamma$ is the Sommerfeld coefficient that probes $D(E_F)$ and is directly related to the quasiparticle effective mass. A linear fit to $C(T) = \gamma T + \beta T^3$ yields $\gamma = 68.88$ mJ/ (mol·$K^2$) and $\beta = 1.06$ mJ/ (mol·$K^4$) for $x = 0$. The corresponding values for $x = 0.40$ are $\gamma = 87.92$ mJ/ (mol·$K^2$) and $\beta = 2.01$ mJ/ (mol·$K^4$). Using the respective values of $\beta$, the Debye temperature $\Theta_{\mathrm{D}} = (12\pi^4 NR/5\beta)^{1/3}$ for $x = 0$ and 0.40 samples is 259.7 K and 210.6 K, respectively. Here, $N$, the number of atoms per formula cell, is 8, and the gas constant $R$ = 8.31 J/mol K. The smaller value of $\Theta_D$ for $x$ = 0.40 indicates reduced lattice stiffness. However, the ~19% change in $\Theta_D$ is surprisingly large given the small mass difference between Fe and Ni and the preservation of the overall crystal structure in both the parent and substituted compositions. This observation highlights the pronounced impact of Ni atoms on lattice dynamics, which is consistent with the accompanying evolution of orbital overlap, Fe/Ni-Te hybridization, and exchange pathways expected upon Ni substitution.

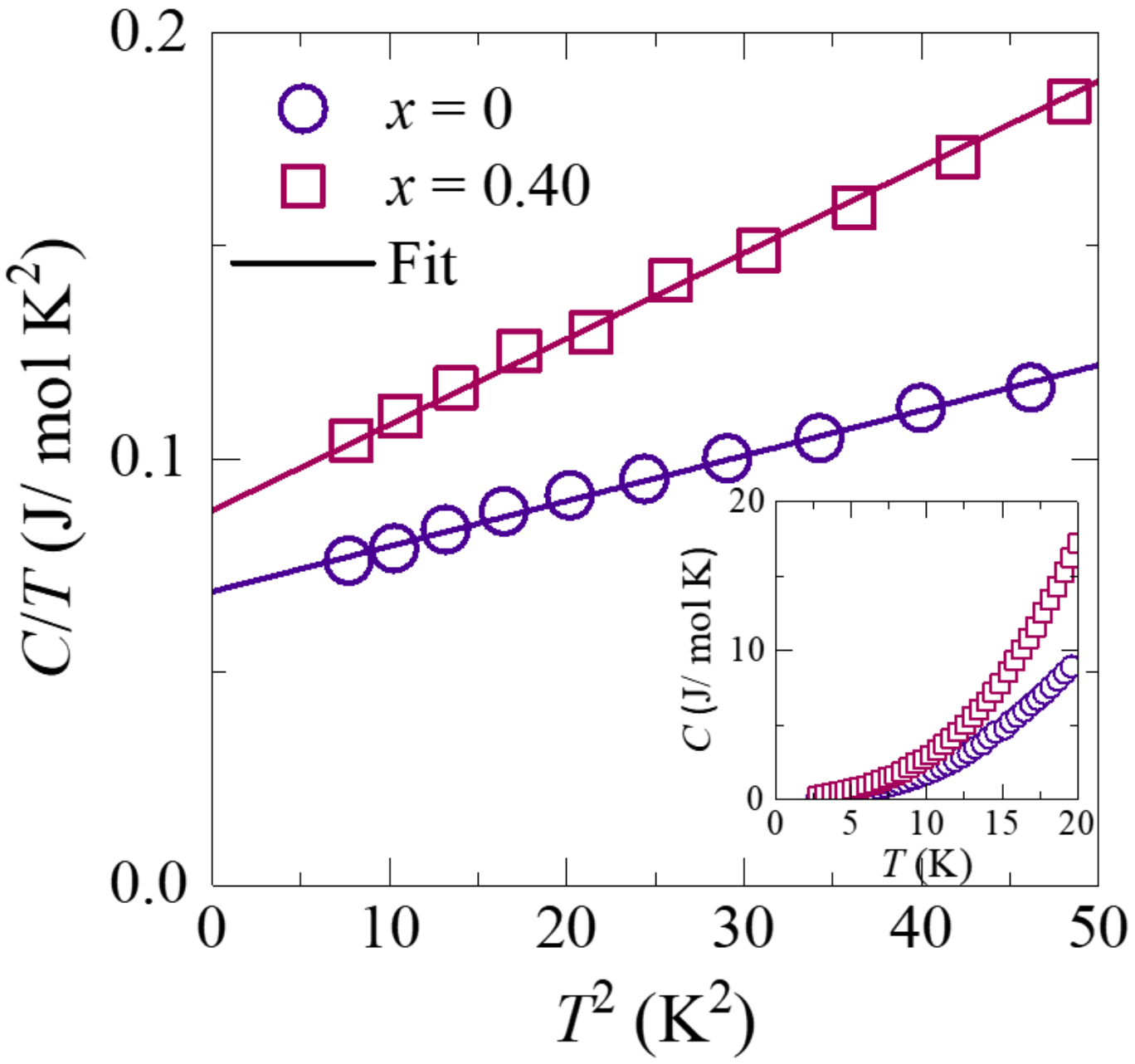

***FIG. 8.*** *Low-temperature specific heat plotted as $C/T$ vs $T^2$ for $x = 0$ and $x = 0.40$ compositions. The red solid line represents the linear fits to $C/T = \gamma + \beta T^2$. Inset: Temperature dependence of specific heat capacity at zero magnetic field measured over the temperature range of 2-20 K.*

The extracted $\gamma$ parameter was used to evaluate $D(E_F)$. Using the relation $\gamma = \frac{\pi^2 K_B^2 D(E_F)}{3}$, the $D(E_F)$ for $x$ = 0 sample is ≈ 29.2 states/(eV·f.u.). Such a large $D(E_F)$ is ascribed to strong electronic correlations due to partially localized Fe-3$d$ bands near $E_F$ [28,45]. The $D(E_F)$ increases to ~37.3 states/(eV·f.u.) for $x$ = 0.40 composition. However, this enhancement contrasts with the drop in the hole carrier density as deduced from the Hall coefficient. This apparent contradiction may be resolved if we consider the increase in the orbital-to-spin moment ratio, $\mu_L/\mu_S$, upon Ni substitution, which indicates a greater localized character of the magnetic moments [40]. This correlated character of the Fe/Ni 3*d* electrons may contribute to the enhanced density of states near the Fermi level.

In conclusion, the dc magnetization, electrical transport, FMR, BLS, and specific heat measurements presented here establish that the partial replacement of Fe atoms with Ni in $Fe_5GeTe_2$ profoundly modifies the magnetic properties of this vdW ferromagnet through a complex interplay of localized and itinerant Fe/Ni-derived states. Despite the similar atomic size and comparable chemical nature of Fe and Ni, substituting up to 40% Ni for Fe leads to a dramatic enhancement of $T_C$ and magnetic anisotropy. In addition to a simple ionic substitution, FMR measurements reveal that Ni incorporation also modifies the local Fe electronic environment, which appears to enhance orbital contribution and seemingly leads to a larger magnetic anisotropy. Concurrently, Ni substitution reduces the hole carrier density, enhances the anomalous Hall response despite a reduced net moment, lowers the Debye temperature, and increases the density of states at the Fermi level. Collectively, these observations point to a significant reconstruction of the electronic structure near the Fermi level, which promotes the synergistic interplay between localized magnetic moments and itinerant spin-polarized states arising presumably from the hybridization of 3*d* and 5*p* orbitals of Fe/Ni and Te, respectively. The pronounced enhancement of $T_C$ is therefore attributed to Ni-induced modifications of the electronic structure along with local Fe-site rearrangements. These findings highlight Ni substitution as an effective strategy for tuning room-temperature ferromagnetism in vdW magnets, providing insights into Fe/Ni-based magnetic systems and their potential spintronic applications.

# Acknowledgements

This work at Morgan State University was supported by the Department of Defense through grant # W911NF2120213. The Brillouin light scattering (BLS) measurements performed by J. T., X. L., and X. L. were supported by the Center for Energy Efficient Magnonics, an Energy Frontier Research Center funded by the U.S. Department of Energy, Office of Science, Office of Basic Energy Sciences, under Contract #DEAC02-76SF00515. The specific-heat measurements performed at the University of Maryland were supported by the National Science Foundation under the Division of Materials Research Grant NSF-DMR 2514293. Identification of commercial equipment is for information purposes only and does not imply endorsement by NIST.